\documentclass[aps,prl,reprint,superscriptaddress,amsmath,amssymb,floatfix]{revtex4-2}

\usepackage{graphicx}
\usepackage{bm}
\usepackage[colorlinks=true,bookmarks=true,linkcolor=blue,citecolor=blue,urlcolor=blue]{hyperref}

\newcommand{\runin}[1]{\textit{#1}\textemdash\ignorespaces}

\begin{document}

\title{Symmetry-enforced uniqueness of the ideal Chern band in the kagome lattice}

\author{Manato Fujimoto}
\affiliation{Department of Applied Physics, The University of Tokyo, Tokyo 113-8656, Japan}

\date{\today}

\begin{abstract}
Ideal Chern bands share the quantum geometry of the lowest Landau level and favor fractional Chern insulators (FCIs), but a lattice generally admits a continuous family of them.
We show that threefold rotation and inversion select a unique ideal band with Chern number one in the kagome lattice.
It is the exact top band of tight-binding Hamiltonians of a spin-1 form, whose nearest-neighbor spin-orbit coupling is $1/\sqrt3$ times the spin-independent hopping.
From these Hamiltonians, we find short-range hopping models with an isolated, nearly ideal, and nearly flat band that hosts FCIs.
\end{abstract}

\maketitle

\begin{figure}[t]
\centering
\includegraphics[width=\columnwidth]{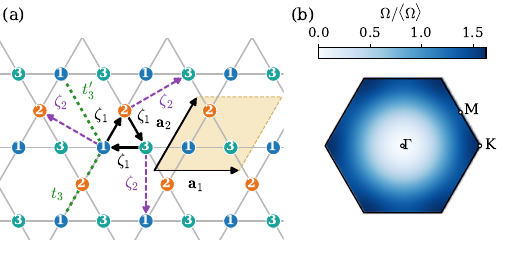}
\caption{Kagome lattice and ideal band.
(a) Sublattices 1, 2, and 3, the unit cell spanned by $\mathbf a_1$ and $\mathbf a_2$ (shaded), and the hops $j\to j+1$ with amplitudes $\zeta_1$ (NN, solid arrows) and $\zeta_2$ (NNN, dashed arrows).
The dotted lines show the two kinds of third-neighbor bonds of a site, through a NN site ($t_3$) and across a hexagon ($t_3'$).
(b) Berry curvature of the ideal band divided by its BZ average.}
\label{fig:lattice}
\end{figure}

\runin{Introduction}The observation of fractional Chern insulators (FCIs)~\cite{Parameswaran2013,Bergholtz2013,Neupert2015,LiuBergholtz2024} in twisted bilayer MoTe$_2$~\cite{Cai2023,Zeng2023,Park2023,Xu2023,Park2026} and rhombohedral multilayer graphene~\cite{Lu2024}, after earlier observations assisted by a magnetic field~\cite{Spanton2018,Xie2021}, has established moir\'e materials as platforms for fractional quantum Hall physics without an external magnetic field~\cite{Cao2026}.
These states have yet to be realized at higher temperatures.
Atomic lattices offer a promising route through their potentially larger hopping and interaction energy scales, provided that they support partially filled Chern bands favorable to fractionalization.
This possibility motivated early proposals for FCIs in topological flat bands~\cite{Tang2011,Sun2011,Neupert2011,Sheng2011,Regnault2011}, including the kagome model with ferromagnetism and spin-orbit coupling~\cite{Tang2011}.
Laughlin-type FCIs at one-third filling were subsequently found in single-orbital and multiorbital kagome models~\cite{Wu2012Zoology,Okamoto2022}.
Monolayers of the van der Waals kagome compounds A$_2$T$_3$X$_4$, with A $=$ K, Rb, or Cs, T $=$ Ni, Pd, or Pt, and X $=$ S or Se, have recently been fabricated~\cite{Bong2026}, and in bulk Cs$_2$Ni$_3$S$_4$ the flat band below the Fermi level has been reached by oxidation to CsNi$_3$S$_4$~\cite{Villalpando2024}.
FCIs have been proposed in monolayer A$_2$T$_3$X$_4$~\cite{Oh2026} and in kagome magnets with noncoplanar spin order~\cite{Tsutsumi2026}.

Besides band flatness, the stability of FCIs depends on the quantum geometry of the Bloch states~\cite{Parameswaran2012,Parameswaran2013,Roy2014,Claassen2015,Jackson2015,Ledwith2020,Ozawa2021,MeraOzawa2021,Wang2021,Ledwith2023}.
An ideal Chern band saturates the inequality between the trace of the quantum metric and the magnitude of the Berry curvature at every momentum~\cite{Roy2014,Jackson2015,Ozawa2021,MeraOzawa2021,Wang2021,Ledwith2023,Estienne2023,CanoWang2026}, as the lowest Landau level does.
Such bands arise in the chiral limit of twisted graphene multilayers~\cite{Tarnopolsky2019,Khalaf2019,Ledwith2020,Ledwith2022,WangLiu2022,PopovTarnopolsky2023,Guerci2024,FujimotoHTQG2025}, and the notion has been extended to higher Chern numbers and higher Landau levels~\cite{Dong2023,MeraOzawa2024,Fujimoto2025,Liu2025}.
In a flat band with this geometry, suitable short-range repulsive interactions support fractional quantum Hall model states as exact ground states~\cite{Ledwith2020,Wang2021,Wang2023,Dong2023}.
Ideal bands can be built on a general lattice, for example by sampling a lowest-Landau-level wave function at the orbital positions, but such constructions need hopping of unlimited range and leave free parameters~\cite{Kapit2010,JianGuQi2013,Behrmann2016,Lee2017,DongMueller2020,Mera2021,Shen2025,Li2026,WangRaca2026,Zhao2026}.
Numerical studies of short-range kagome models have found parameter regions close to this geometry~\cite{Jackson2015,Oh2026}, but without an exact ideal band to compare with, they do not reveal which ideal band, if any, the bands in these regions approach, or why the kagome lattice comes close to this geometry.

Here we show that threefold rotation and inversion leave the kagome lattice with one orbital per site only one ideal band with Chern number $|C|=1$, up to time reversal and sublattice gauge transformations, for hopping of any range.
It is the exact top band of tight-binding Hamiltonians of the spin-1 form $\mathbf n(\mathbf k)\cdot\mathbf L$, whose nearest-neighbor spin-orbit coupling is $1/\sqrt3$ times the spin-independent hopping.
The simplest of these Hamiltonians has rapidly decaying hoppings.
Its nearest- and next-nearest-neighbor hoppings alone already give an isolated top band that is nearly ideal and nearly flat.
When these two hoppings are varied around this model, the nearly ideal bands form a valley, and a same-sublattice hopping between third neighbors makes most of them nearly flat without changing their Bloch states.
Exact diagonalization at the top-band filling $\nu=2/3$ finds FCIs along the valley.

\runin{Kagome lattice model}The primitive vectors $\mathbf a_1,\mathbf a_2$ have length $a$ and enclose $60^\circ$, and the three sublattices sit at the corners of a triangle [Fig.~\ref{fig:lattice}(a)].
We take the origin at the center of this triangle, so that the sublattice positions are $\mathbf r_1=-(\mathbf a_1+\mathbf a_2)/6$ and $\mathbf r_{j+1}=R\,\mathbf r_j$, where $R$ is the matrix of the clockwise rotation by $120^\circ$.
We require the Hamiltonian to be symmetric under the threefold rotation $C_3$ by $R$ about the origin, which maps sublattice $j$ to $j+1$, and under inversion about a site, which maps each sublattice onto itself.
The uniqueness of the ideal band shown below rests on these two properties.

We consider one orbital per site and assume that the electrons are fully spin polarized perpendicular to the lattice plane.
The polarization breaks time-reversal symmetry and allows the bands to carry nonzero Chern numbers.
For the polarized electrons, we allow complex hopping amplitudes of arbitrary range,
\begin{equation}
H=\sum_{\mathbf R,\mathbf R'}\sum_{\alpha,\beta=1}^{3}
\xi_{\alpha\beta}(\mathbf R-\mathbf R')
c_{\mathbf R\alpha}^{\dagger}c_{\mathbf R'\beta},
\label{eq:realspaceH}
\end{equation}
where $c_{\mathbf R\alpha}^{\dagger}$ creates an electron on sublattice $\alpha$ in unit cell $\mathbf R$.
We take the orbitals real, so that each amplitude $\xi_{\alpha\beta}$ consists of a real spin-independent hopping and an imaginary spin-orbit coupling (SOC) acting on the polarized spin~\cite{Guo2009,Tang2011,XuLianZhang2015}.

We write the Bloch Hamiltonian $H(\mathbf k)$ with the Bloch phases $e^{i\mathbf k\cdot(\mathbf R+\mathbf r_\alpha)}$, which include the sublattice positions.
Inversion then gives $H(-\mathbf k)=H(\mathbf k)$, and $C_3$ gives $H(R\mathbf k)=\Pi H(\mathbf k)\Pi^\dagger$, where $\Pi$ permutes the components cyclically as $j\to j+1$.
The cell-periodic Bloch vector $u_{\mathbf k}$ of a nondegenerate band, an eigenvector of $H(\mathbf k)$, therefore satisfies $u_{-\mathbf k}\propto u_{\mathbf k}$ and $u_{R\mathbf k}\propto\Pi u_{\mathbf k}$.
Because the Bloch phases include the positions, $H(\mathbf k)$ is not periodic in $\mathbf k$, and shifting $\mathbf k$ by a reciprocal-lattice vector $\mathbf G=m_1\mathbf b_1+m_2\mathbf b_2$ with $\mathbf b_i\cdot\mathbf a_j=2\pi\delta_{ij}$ gives the boundary conditions
\begin{equation}
H(\mathbf k+\mathbf G)=W_{\mathbf G}H(\mathbf k)W_{\mathbf G}^\dagger,\qquad u_{\mathbf k+\mathbf G}\propto W_{\mathbf G}u_{\mathbf k},
\label{eq:boundary}
\end{equation}
where $W_{\mathbf G}=\mathrm{diag}(1,(-1)^{m_2},(-1)^{m_1})$.
We use this embedding throughout, since the quantum geometry depends on the positions assigned to the orbitals~\cite{SimonRudner2020,Huhtinen2022,Okuma2024,WangRaca2026}.

\runin{Ideal band and its lattice realizations}We first ask which ideal band a Hamiltonian with $C_3$ and inversion symmetries can have as an isolated band, without restricting the hopping range or the phases of the hopping amplitudes.
For a normalized cell-periodic Bloch vector $|u_{\mathbf k}\rangle$, the quantum geometric tensor $Q_{ab}(\mathbf k)=\langle\partial_a u|\bigl(1-|u\rangle\langle u|\bigr)|\partial_b u\rangle$ ($a,b=x,y$), with $\partial_a=\partial/\partial k_a$, defines the quantum metric $g_{ab}(\mathbf k)=\operatorname{Re}Q_{ab}(\mathbf k)$ and the Berry curvature $\Omega(\mathbf k)=-2\operatorname{Im}Q_{xy}(\mathbf k)$~\cite{Provost1980,Berry1984}.
They satisfy $\operatorname{tr}g\geq|\Omega|$ at every momentum, and an ideal band with $C=+1$ saturates this bound, $\operatorname{tr}g(\mathbf k)=\Omega(\mathbf k)$~\cite{Roy2014,Ozawa2021,Wang2021,Ledwith2023}.
This condition admits an unnormalized Bloch vector $\tilde u_{\bar k}$ that depends on $\mathbf k$ only through $\bar k=k_x-ik_y$ and is holomorphic in it~\cite{Claassen2015,Lee2017,MeraOzawa2021,Wang2021,Ledwith2023}.
The corresponding normalized state is $|u_{\mathbf k}\rangle=|\tilde u_{\bar k}\rangle/\sqrt{\langle\tilde u_{\bar k}|\tilde u_{\bar k}\rangle}$.

Each component has the boundary conditions of a lowest-Landau-level wave function of one particle on the Brillouin zone (BZ), viewed as a torus pierced by $C$ flux quanta, and such a function is fixed by the positions of its zeros.
We now explain how the constraints that the symmetries impose on $u_{\mathbf k}$ fix the number of zeros, their positions, the form of the functions, and the ratios between the components.
The rotation $C_3$ maps the three components of $\tilde u_{\bar k}$ onto one another, so none of them vanishes identically.
The boundary conditions in Eq.~\eqref{eq:boundary} and the Chern number then fix the number of zeros of each component in the BZ to $C=1$~\cite{Wang2021,Wang2023,Hatsugai1993,MeraOzawa2022} (Appendix~\ref{app:zeros}).
Inversion fixes where these zeros lie.
We take the three M points to be $\mathbf M_1=(\mathbf b_1+\mathbf b_2)/2$ and $\mathbf M_{j+1}=R\mathbf M_j$.
Since $\mathbf M_j$ differs from $-\mathbf M_j$ by $2\mathbf M_j$, inversion and Eq.~\eqref{eq:boundary} give $u_{\mathbf M_j}\propto W_{2\mathbf M_j}u_{\mathbf M_j}$, where $W_{2\mathbf M_j}$ reverses the sign of component $j$ relative to the other two.
Either component $j$ or the other two components therefore vanish at $\mathbf M_j$~\cite{Hwang2026}.
Since the three components have only three zeros in total, each M point holds only one of them, and the zero of component $j$ is at $\mathbf M_j$.

Haldane's modified sigma function $\sigma(\bar k)$ vanishes only at the reciprocal-lattice points, once in each BZ, and has the boundary conditions of a lowest-Landau-level wave function with one flux quantum~\cite{Haldane2018}.
We move its zero to $\mathbf M_j$ and obtain
\begin{equation}
f_j(\bar k)=\sigma(\bar k-\bar M_j)\,e^{\pi M_j\bar k/A_{\rm BZ}},
\label{eq:fj}
\end{equation}
where $M_j=M_{j,x}+iM_{j,y}$ is the complex coordinate of $\mathbf M_j$, $\bar M_j$ is its complex conjugate, and $A_{\rm BZ}$ is the BZ area.
The exponential factor gives $f_j$ the boundary conditions of component $j$ (Appendix~\ref{app:fj}).
Since a lowest-Landau-level wave function with one flux quantum is fixed up to a constant by the position of its zero, each component is $(\tilde u_{\bar k})_j=\gamma_jf_j(\bar k)$ with a constant $\gamma_j$ (Appendix~\ref{app:components}).
In the coordinate $\bar k$, the rotation $R$ is multiplication by $\omega=e^{2\pi i/3}$, and $\sigma(\omega\bar k)=\omega\sigma(\bar k)$ on the hexagonal lattice gives $f_{j+1}(\omega\bar k)=\omega f_j(\bar k)$ (Appendix~\ref{app:fj}).
In components, the constraint $u_{R\mathbf k}\propto\Pi u_{\mathbf k}$ from $C_3$ reads $(\tilde u_{\omega\bar k})_{j+1}\propto(\tilde u_{\bar k})_j$, with a proportionality factor that does not depend on $j$.
With $(\tilde u_{\bar k})_j=\gamma_jf_j(\bar k)$ and $f_{j+1}(\omega\bar k)=\omega f_j(\bar k)$, the ratio $\gamma_{j+1}/\gamma_j$ equals this factor divided by $\omega$ and is the same for all $j$.
We write $\gamma_{j+1}=\tau\gamma_j$, where $\tau^3=1$ because three steps return to the first component.
The three constants have equal magnitudes, and the ideal band is
\begin{equation}
\tilde u_{\bar k}=\bigl(f_1(\bar k),\,\tau f_2(\bar k),\,\tau^2f_3(\bar k)\bigr).
\label{eq:idealband}
\end{equation}
The three values of $\tau$ are related by the sublattice gauge transformation that multiplies the components by $(1,\omega,\omega^2)$.
Since the three components never vanish together, Eq.~\eqref{eq:idealband} defines a smooth band, and the isolated ideal band with $C=+1$ exists and is unique up to sublattice gauge transformations.
The band with $C=-1$ is its time reversal.
Because $C_3$, inversion, and the embedding fix the band, they also fix its Berry curvature, which vanishes at $\Gamma$ and peaks at K [Fig.~\ref{fig:lattice}(b)].
We denote the normalized state of the ideal band by $u_{\sigma\mathbf k}$, where the subscript refers to the sigma function.

\paragraph*{Family of parent Hamiltonians.}
We next find the Hamiltonians whose top band is this ideal band, which we call its parent Hamiltonians, using a basis that contains the state of the ideal band.
In the gauge $\tau=\omega$ of Eq.~\eqref{eq:idealband}, the components obey the identity
\begin{equation}
\sum_{j=1}^{3}(\tilde u_{\bar k})_j^2=0
\label{eq:nullidentity}
\end{equation}
(Appendix~\ref{app:identity}).
This identity holds only in this gauge, since the sum of squares without complex conjugation is not invariant under the phases $(1,\omega,\omega^2)$ of a sublattice gauge transformation.
Since $\langle u_{\sigma\mathbf k}^*|u_{\sigma\mathbf k}\rangle=\sum_j(u_{\sigma\mathbf k})_j^2$, the identity means that $u_{\sigma\mathbf k}$ is orthogonal to its complex conjugate $u_{\sigma\mathbf k}^*$.
The vector $\hat{\mathbf n}_\sigma(\mathbf k)=-i\,u_{\sigma\mathbf k}^*\times u_{\sigma\mathbf k}$ is then real, of unit length, and orthogonal to both [Eq.~\eqref{eq:nfromv}].
We write it as the state $|0_{\sigma\mathbf k}\rangle$, so that $u_{\sigma\mathbf k}$, $u_{\sigma\mathbf k}^*$, and $|0_{\sigma\mathbf k}\rangle$ form an orthonormal basis at each momentum.
We let the spin-1 generators $(L_\mu)_{\alpha\beta}=-i\epsilon_{\mu\alpha\beta}$ act on the three sublattice components~\cite{Green2010}.
The three basis states are then the eigenstates of $\hat{\mathbf n}_\sigma\cdot\mathbf L$ with the eigenvalues $+1$, $-1$, and $0$, which makes $u_{\sigma\mathbf k}$ the spin-1 coherent state along $\hat{\mathbf n}_\sigma$~\cite{Radcliffe1971,Arecchi1972} (Appendix~\ref{app:spin1}).

In this basis, a Hamiltonian is a parent if and only if its two elements $\langle0_{\sigma\mathbf k}|H|u_{\sigma\mathbf k}\rangle$ and $\langle u_{\sigma\mathbf k}^*|H|u_{\sigma\mathbf k}\rangle$ vanish and $u_{\sigma\mathbf k}$ has the highest energy.
Every parent is therefore the energy of the ideal band times $|u_{\sigma\mathbf k}\rangle\langle u_{\sigma\mathbf k}|$ plus a Hermitian term that acts only on $u_{\sigma\mathbf k}^*$ and $|0_{\sigma\mathbf k}\rangle$, may mix these two states, and has eigenvalues below that energy.
Among these parents, we consider the family linear in $\hat{\mathbf n}_\sigma\cdot\mathbf L$,
\begin{equation}
H(\mathbf k)=c_0(\mathbf k)+c_1(\mathbf k)\,\hat{\mathbf n}_\sigma(\mathbf k)\cdot\mathbf L
\label{eq:Hsigma}
\end{equation}
with real $c_0$ and $c_1>0$, which assign the energies $c_0+c_1$, $c_0-c_1$, and $c_0$ to $u_{\sigma\mathbf k}$, $u_{\sigma\mathbf k}^*$, and $|0_{\sigma\mathbf k}\rangle$.
Since $\hat{\mathbf n}_\sigma\cdot\mathbf L=|u_{\sigma\mathbf k}\rangle\langle u_{\sigma\mathbf k}|-|u_{\sigma\mathbf k}^*\rangle\langle u_{\sigma\mathbf k}^*|$ transforms like the Hamiltonian under $C_3$, inversion, and the shifts of Eq.~\eqref{eq:boundary}, which act in this gauge by real matrices up to phases, these Hamiltonians have $C_3$ and inversion symmetries when $c_0$ and $c_1$ are periodic and invariant under these operations.
All members of this family differ only in their energies, so the dispersion $c_0+c_1$ of the ideal band can be changed without changing its Bloch states.
The simplest member, with $c_0=0$ and $c_1=\Delta_0>0$, is the flat-band model $H_{\rm flat}(\mathbf k)=\Delta_0\,\hat{\mathbf n}_\sigma(\mathbf k)\cdot\mathbf L$, whose three bands are completely flat with the ideal band at the top.

\paragraph*{Realization in the kagome lattice.}
We look for hoppings of Eq.~\eqref{eq:realspaceH} that realize Eq.~\eqref{eq:Hsigma}, and from them we find short-range hopping models with an isolated, nearly ideal, and nearly flat band.
For a direct comparison with Eq.~\eqref{eq:Hsigma}, we express the hoppings in the gauge $\tau=\omega$ used there, rather than in the real orbitals of Eq.~\eqref{eq:realspaceH}.
The hops $j\to j+1$ run clockwise around every triangle [Fig.~\ref{fig:lattice}(a)], and the reverse hops have the conjugate amplitudes.
We write the amplitude of the hop $j\to j+1$ between $n$th neighbors as $\zeta_n$, with $n=1$ for nearest neighbors (NN) and $n=2$ for next-nearest neighbors (NNN).
We decompose the Bloch Hamiltonian $H(\mathbf k)$ in this gauge as
\begin{equation}
H(\mathbf k)=c_0(\mathbf k)+\mathbf n(\mathbf k)\cdot\mathbf L+S(\mathbf k),
\label{eq:nL}
\end{equation}
where $c_0=\operatorname{tr}H/3$, the imaginary part of $H$ is antisymmetric and of the form $\mathbf n\cdot\mathbf L$ with a real vector $\mathbf n$, and $S$ is real and traceless.
Same-sublattice hoppings that are equal on the three sublattices enter only $c_0$, and since inversion gives opposite bonds the same amplitude, intersublattice hoppings that are imaginary in this gauge enter only $\mathbf n\cdot\mathbf L$ and real ones only $S$.

Like $\hat{\mathbf n}_\sigma\cdot\mathbf L$, the term $\mathbf n\cdot\mathbf L$ has the eigenvalues $\pm|\mathbf n(\mathbf k)|$ and $0$, and its top state is the spin-1 coherent state along $\hat{\mathbf n}=\mathbf n/|\mathbf n|$ (Appendix~\ref{app:spin1}).
A Hamiltonian made of $c_0$ and $\mathbf n\cdot\mathbf L$ alone therefore has the ideal band as its top band if and only if $\mathbf n=c_1\hat{\mathbf n}_\sigma$ with $c_1>0$, which makes it a member of Eq.~\eqref{eq:Hsigma}.
The flat-band model consists of $\mathbf n\cdot\mathbf L$ alone, and all its hoppings are purely imaginary in this gauge, although the ideal band was obtained without any assumption on the hopping phases.
These hoppings are real multiples of $\zeta_1$ and decay rapidly with distance, which allows us to truncate them at a finite range.

\begin{figure*}[t]
\centering
\includegraphics[width=\textwidth]{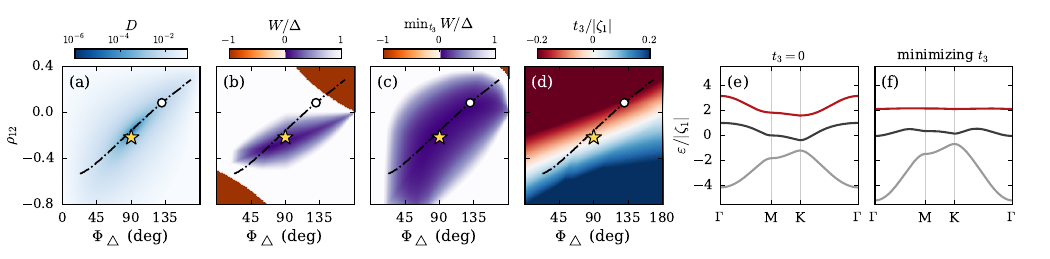}
\caption{Ideality and flatness in the $(\Phi_\triangle,\rho_{12})$ plane of the model with $\zeta_1$, $\zeta_2$, and the same-sublattice hopping $t_3$.
(a) Distance $D$ from the ideal band and (b) $W/\Delta$ for $t_3=0$.
(c) $W/\Delta$ minimized over $t_3$ and (d) the minimizing $t_3$ in units of $|\zeta_1|$.
In (b,c), orange marks negative $W/\Delta$, where the top and middle bands overlap.
The dash-dotted line follows the minimum of $D$ over $\rho_{12}$ at each $\Phi_\triangle$ where this minimum is below $0.03$, and the star marks the flat-band model truncated after NNN.
(e,f) Bands at the valley point $(\Phi_\triangle,\rho_{12})=(130^\circ,0.085)$ marked by the circle, in units of $|\zeta_1|$, for $t_3=0$ and for the minimizing $t_3$.}
\label{fig:maps}
\end{figure*}

We quantify the departure of a band from the ideal band by the average weight of its normalized Bloch vector $|u_{\mathbf k}\rangle$ outside the ideal band,
\begin{equation}
D=1-\frac{1}{A_{\mathrm{BZ}}}\int_{\mathrm{BZ}}|\langle u_{\sigma\mathbf k}|u_{\mathbf k}\rangle|^2\,d^2k,
\label{eq:D}
\end{equation}
where $u_{\sigma\mathbf k}$ is written in the same sublattice gauge as $u_{\mathbf k}$ and shares its $C_3$ eigenvalue at $\Gamma$.
The $C_3$ eigenvalue fixes $\tau$ in Eq.~\eqref{eq:idealband}, since the three values of $\tau$ give orthogonal states at $\Gamma$.
Since the ideal band is unique, $D$ of a band with $C=+1$ vanishes if and only if the trace violation $\frac{1}{2\pi}\int_{\mathrm{BZ}}(\operatorname{tr}g-|\Omega|)\,d^2k$ vanishes.
We characterize band flatness by the ratio of the top-band width $W$ to the indirect gap $\Delta$ between the top and middle bands.
Strictly finite-range hopping precludes an isolated Chern band that is exactly flat~\cite{Chen2014,DubailRead2015} or exactly ideal~\cite{Zhao2026}.
The flat-band model truncated after NNN nevertheless has a nearly ideal top band with a small $W/\Delta$ [star in Fig.~\ref{fig:maps}(a,b)].
We keep only $\zeta_1$ and $\zeta_2$ among the intersublattice hoppings.

We parametrize the two amplitudes by the flux $\Phi_\triangle=3\arg\zeta_1$ (mod $2\pi$) through a triangle and the hopping ratio $\rho_{12}=\zeta_2/\zeta_1$, which do not depend on the sublattice gauge, and we take $\rho_{12}$ real, as in the flat-band model.
In the real-orbital gauge of Eq.~\eqref{eq:realspaceH}, the NN amplitude is $-t_1+i\lambda_1$, which consists of the spin-independent hopping $-t_1$ and the SOC $i\lambda_1$.
For $t_1>0$ and $\lambda_1\geq0$, the flux gives the strength of the SOC relative to the spin-independent hopping, $\lambda_1/t_1=\tan[(180^\circ-\Phi_\triangle)/3]$.
This ratio is $1/\sqrt3$ at $\Phi_\triangle=90^\circ$.
In the gauge $\tau=\omega$, the branch of $\arg\zeta_1$ that contains the flat-band model gives $\zeta_1=-i|\zeta_1|e^{i(\Phi_\triangle-90^\circ)/3}$ and $\zeta_2=\rho_{12}\zeta_1$.
All hoppings are then purely imaginary on the line $\Phi_\triangle=90^\circ$.
The flat-band model truncated after NNN lies on this line [star in Fig.~\ref{fig:maps}(a)].
At fixed $|\zeta_1|$, we vary $\Phi_\triangle$ and $\rho_{12}$ and quote energies in units of $|\zeta_1|$.

Figure~\ref{fig:maps}(a) shows $D$ in this plane.
At each $\Phi_\triangle$, the value of $\rho_{12}$ that minimizes $D$ defines a valley of nearly ideal bands, which extends over a wide range of $\Phi_\triangle$ [dash-dotted line in Fig.~\ref{fig:maps}(a)].
Without same-sublattice hopping, $W/\Delta$ is small only in a narrow range of $\Phi_\triangle$ along the valley [Fig.~\ref{fig:maps}(b)].

The dispersion along the valley can be reduced by the shortest same-sublattice hoppings, which connect a site to its third neighbors at distance $a$, four through a NN site and two across a hexagon, with amplitudes $t_3$ and $t_3'$ [Fig.~\ref{fig:lattice}(a)].
We take $t_3=t_3'$, so that all six third-neighbor bonds of every site carry the same amplitude and these hoppings enter only $c_0$.
A term in $c_0$ changes the dispersion without changing the Bloch states, $D$, or the direct gaps, as in flattening by a momentum-dependent scalar term.
With $t_3$ chosen at each point to minimize $W/\Delta$, this ratio is small along most of the valley [Fig.~\ref{fig:maps}(c)], and the minimizing $t_3$ changes sign along the valley [Fig.~\ref{fig:maps}(d)].
At the valley point marked by the circle, well away from $\Phi_\triangle=90^\circ$, this hopping makes the top band nearly flat and widens the indirect gap [Fig.~\ref{fig:maps}(e,f)].

\runin{Interaction effects}We now add the Coulomb interaction (Appendix~\ref{app:ed}) and quote energies in units of $V=e^2/4\pi\epsilon_0\epsilon_r a$, the Coulomb energy at the distance $a$, with $\epsilon_r$ the dielectric constant.

Because the three bands span the sublattice space, the Hartree--Fock self-energy of all three filled bands is a constant, and the self-energy of the two lower bands is this constant minus the Fock self-energy $\Sigma_{\rm F}(\mathbf k)$ of the filled top band (Appendix~\ref{app:selfenergy}).
For the unique ideal band and this interaction, $\Sigma_{\rm F}$ is a linear function of $\Omega$ [Fig.~\ref{fig:lattice}(b)] to within $2\%$ of its variation over the BZ, as found for the hole dispersion of other ideal bands~\cite{JiYang2024}.
The electrons of the top band, with the bare dispersion $\varepsilon(\mathbf k)$, feel the Hartree--Fock band $\varepsilon(\mathbf k)-\Sigma_{\rm F}(\mathbf k)$, which for a flat bare band ($\varepsilon=0$) decreases linearly with $\Omega$, with its maximum at $\Gamma$ and its minima at K and K$'$.

At the filling $\nu=2/3$, the top band holds two thirds of an electron, or one third of a hole, per unit cell, and the natural variables are the holes.
For the holes, normal ordering after a particle-hole transformation~\cite{Grushin2012,Lauchli2013,Abouelkomsan2020,Lin2026} generates the one-body term $-\Sigma_{\rm F}(\mathbf k)$, which cancels the sign-reversed self-energy from the two filled lower bands up to a constant (Appendix~\ref{app:selfenergy}).
The holes therefore feel only the bare dispersion, $-\varepsilon(\mathbf k)$, within the single-band projection.
In the limit of a flat bare band and a large gap to the middle band, only the interaction projected onto the top band remains, which we call the projected problem.
Since its spectrum is set by the Bloch states of the top band alone and scales with $V$, its map over the plane can be compared directly with that of $D$ in Fig.~\ref{fig:maps}(a).

We solve the projected problem by exact diagonalization (ED) on a torus of $N=36$ unit cells at the points of the plane of Fig.~\ref{fig:maps} (Appendix~\ref{app:edmethod}), and identify an FCI when the three lowest states lie at zero momentum, as the three FCI ground states do on this torus, and the gap $\Delta_{\rm MB}=E_4-E_3$ to the next state exceeds their splitting $\delta=E_3-E_1$.

\begin{figure}[t]
\centering
\includegraphics[width=\columnwidth]{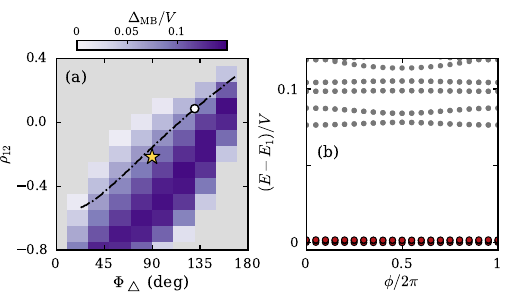}
\caption{The projected problem at $\nu=2/3$ solved by ED on the $N=36$ torus.
(a) Many-body gap $\Delta_{\rm MB}$ on the plane of Fig.~\ref{fig:maps}, with the same lines and symbols.
Gray cells are not FCIs.
(b) Spectral flow at the circle under a boundary phase $\phi$ along one side of the torus, with the three lowest states in red.}
\label{fig:ed}
\end{figure}

ED finds FCIs along the valley [Fig.~\ref{fig:ed}(a)].
The FCI region ends toward positive $\rho_{12}$ and at large $\Phi_\triangle$ with negative $\rho_{12}$.
Within the FCI region, the gap is largest on a ridge that runs along the valley at lower $\rho_{12}$.
Exact ideality does not necessarily coincide with the largest FCI gap~\cite{Fonseca2025,LiuBergholtz2025,ShiCano2025,Sarkar2026,Zhang2025Beyond}.
At the circle, the three lowest states stay nearly degenerate under the insertion of one flux quantum, and the gap above them stays open [Fig.~\ref{fig:ed}(b)], as expected for an FCI.

\runin{Discussion}We have shown that $C_3$ and inversion leave the kagome lattice only one ideal Chern band with $|C|=1$, which admits parent Hamiltonians of the spin-1 form of Eq.~\eqref{eq:Hsigma}.
Nearly ideal bands of short-range models form a valley through the flat-band model truncated after NNN, and a same-sublattice hopping flattens them without changing their Bloch states.
The interaction gives the ideal band a Hartree--Fock dispersion that follows its Berry curvature.
Within the projection onto the top band, ED at $\nu=2/3$ finds FCIs along the valley.

Oh \textit{et al.}~\cite{Oh2026} proposed FCIs in the monolayer of the layered compound Cs$_2$Pd$_3$S$_4$~\cite{BrongerHuster1971,Bong2026}.
Its tight-binding model~\cite{Oh2026}, reduced to $\zeta_1$, $\zeta_2$, and $t_3$ with real $\rho_{12}$, has $\Phi_\triangle\approx155^\circ$, $\rho_{12}\approx0.14$, and $t_3=t_3'\approx-0.22|\zeta_1|$.
Although its SOC is much weaker than in the flat-band model, this point lies near the valley of Fig.~\ref{fig:maps}(a) and inside the FCI region of Fig.~\ref{fig:ed}(a), on the side of the large gaps.
Its $t_3$ has the sign of the minimizing $t_3$ of Fig.~\ref{fig:maps}(d) and a somewhat larger magnitude.
ED of the full material model also supports an FCI at top-band electron filling $\nu=2/3$~\cite{Oh2026}.
Finding other candidate materials near the valley is left for future work.

The same model also arises without SOC, for electrons coupled to a noncoplanar magnetic order~\cite{Ohgushi2000,Tsutsumi2026}.
With strong Hund coupling to an umbrella order, the solid angle spanned by the spins on the three sublattices sets $\Phi_\triangle$ and the ratio of the NNN and NN hoppings sets $\rho_{12}$.

The constructions that sample a lowest-Landau-level wave function at the orbital positions leave free the shift of the sampled wave function and the orbital weights~\cite{Kapit2010,DongMueller2020,Li2026,WangRaca2026,Zhao2026}.
In the kagome lattice, $C_3$ and inversion fix both, so the unique band is, up to sublattice phases, the one sampled with equal weights and with its origin at the center of a hexagon.
Whether symmetry fixes the ideal band in the same way on other lattices in which rotations map all sites onto one another, such as the star, ruby, and maple-leaf lattices~\cite{ChenStar2012,HuRuby2011,HeMaple2024}, is an open question, since the zeros of more components must then be pinned by the same symmetry.

\begin{acknowledgments}
\runin{Acknowledgments}This work was supported by Japan Society for the Promotion of Science (JSPS) KAKENHI Grant Numbers JP23KJ0339 and JP24K16987, and JST PRESTO Grant Number JPMJPR25H8.
The numerical calculations were carried out on Heian at the Yukawa Institute for Theoretical Physics, Kyoto University, and on a local workstation.
The author used Claude (Anthropic) to write and debug the code for the exact diagonalization and for the figures.
\end{acknowledgments}

\appendix

\section{Components of the ideal band}
\label{app:ideal}

Here we count the zeros of the components, show that the functions $f_j$ have the boundary conditions of the components, and derive the form of the components and Eq.~\eqref{eq:nullidentity}.

\subsection{Number of zeros of the components}
\label{app:zeros}

We show that the number $N_j$ of zeros of the component $(\tilde u_{\bar k})_j$ in the BZ equals $C$.
A common zero of the three components can be removed by dividing them by a holomorphic function that vanishes there, and we choose $\tilde u_{\bar k}$ without common zeros.
With this choice, $u_{\mathbf k}=\tilde u_{\bar k}/\sqrt{\langle\tilde u_{\bar k}|\tilde u_{\bar k}\rangle}$ is smooth over the whole BZ.
We write its components as $(u_{\mathbf k})_l=|(u_{\mathbf k})_l|e^{i\theta_l}$, where $\theta_l$ is the phase of $(\tilde u_{\bar k})_l$.
Since $\sum_l|(u_{\mathbf k})_l|^2=1$, the Berry connection of $u_{\mathbf k}$ is $\mathbf A=i\langle u_{\mathbf k}|\nabla u_{\mathbf k}\rangle=-\sum_l|(u_{\mathbf k})_l|^2\nabla\theta_l$.
For normalized vectors, Eq.~\eqref{eq:boundary} reads $u_{\mathbf k+\mathbf G}=e^{i\phi_{\mathbf G}(\mathbf k)}W_{\mathbf G}u_{\mathbf k}$.
This relation shows that $|(u_{\mathbf k})_l|$ is periodic and that the shift by $\mathbf G$ changes the three phases $\theta_l$ by the same $\phi_{\mathbf G}(\mathbf k)$, up to constants $\pi$ from the signs in $W_{\mathbf G}$.
The vector field $\mathbf A+\nabla\theta_j=\sum_l|(u_{\mathbf k})_l|^2\nabla(\theta_j-\theta_l)$ is then periodic.
Its line integral around the boundary of a unit cell of the reciprocal lattice vanishes, since opposite edges are traversed in opposite directions.
We take the boundary away from the zeros, traverse it counterclockwise, and obtain
\begin{equation}
2\pi C=\oint\mathbf A\cdot d\mathbf k=-\oint\nabla\theta_j\cdot d\mathbf k=2\pi N_j.
\label{eq:zerocount}
\end{equation}
The first equality follows from Stokes's theorem.
The first two equalities hold for any isolated band~\cite{Kohmoto1985,Li2024,Hwang2026}.
The last equality follows from the argument principle.
Conversely, each component of Eq.~\eqref{eq:idealband} has one zero, and Eq.~\eqref{eq:zerocount} then gives $C=1$ for this band.

\subsection{The functions \texorpdfstring{$f_j$}{fj}}
\label{app:fj}

For the hexagonal lattice, Haldane's modified sigma function is the Weierstrass sigma function.
It is odd, has simple zeros only at the reciprocal-lattice points with $\sigma(\bar k)=\bar k+O(\bar k^3)$ near $\bar k=0$, and is quasi-periodic,
\begin{equation}
\sigma(\bar k+\bar G)=\eta_G\,e^{\pi G(\bar k+\bar G/2)/A_{\rm BZ}}\,\sigma(\bar k),
\label{eq:sigmaqp}
\end{equation}
where $G=G_x+iG_y$ is a reciprocal-lattice vector written as a complex number, $\bar G$ is its complex conjugate, and $\eta_G=+1$ if $G/2$ is a reciprocal-lattice vector and $\eta_G=-1$ otherwise.
Since multiplication by $\omega$ maps the reciprocal lattice onto itself, this function satisfies $\sigma(\omega\bar k)=\omega\sigma(\bar k)$.
From the definition in Eq.~\eqref{eq:fj}, we obtain
\begin{equation}
\begin{split}
&f_j(\bar k+\bar G)\\
&\quad=\sigma(\bar k-\bar M_j+\bar G)\,e^{\pi M_j(\bar k+\bar G)/A_{\rm BZ}}\\
&\quad=\eta_G\,e^{\pi G(\bar k-\bar M_j+\bar G/2)/A_{\rm BZ}}\,\sigma(\bar k-\bar M_j)\,e^{\pi M_j(\bar k+\bar G)/A_{\rm BZ}}\\
&\quad=\eta_G\,e^{\pi G(\bar k+\bar G/2)/A_{\rm BZ}}\,e^{\pi(M_j\bar G-G\bar M_j)/A_{\rm BZ}}\,f_j(\bar k).
\end{split}
\end{equation}
The last factor equals $(-1)^{m_1+m_2}$, $(-1)^{m_1}$, and $(-1)^{m_2}$ for $j=1,2,3$, that is, $(-1)^{m_1+m_2}(W_{\mathbf G})_{jj}$.
These results give
\begin{equation}
f_j(\bar k+\bar G)=s_{\mathbf G}(\bar k)\,(W_{\mathbf G})_{jj}\,f_j(\bar k)
\label{eq:fjshift}
\end{equation}
with $s_{\mathbf G}(\bar k)=(-1)^{m_1+m_2}\eta_G\,e^{\pi G(\bar k+\bar G/2)/A_{\rm BZ}}$.
Since $s_{\mathbf G}$ is common to the three functions, these boundary conditions have the form of Eq.~\eqref{eq:boundary}.
In the coordinate $\bar k$, the rotation $R$ is multiplication by $\omega$, which means $\bar M_{j+1}=\omega\bar M_j$ and $M_{j+1}=\bar\omega M_j$.
Together with $\sigma(\omega\bar k)=\omega\sigma(\bar k)$, these relations give
\begin{equation}
f_{j+1}(\omega\bar k)=\sigma\bigl(\omega(\bar k-\bar M_j)\bigr)\,e^{\pi M_j\bar k/A_{\rm BZ}}=\omega f_j(\bar k).
\label{eq:fjrot}
\end{equation}
This relation is the counterpart of the constraint $u_{R\mathbf k}\propto\Pi u_{\mathbf k}$ from $C_3$.
For $\mathbf G=2\mathbf M_j$, $\eta_G=-1$ since $\mathbf M_j$ is not a reciprocal-lattice vector.
With this value, Eq.~\eqref{eq:sigmaqp} becomes $\sigma(\bar k+\bar M_j)=-e^{2\pi M_j\bar k/A_{\rm BZ}}\sigma(\bar k-\bar M_j)$.
Since $\sigma$ is odd, $f_j$ is even,
\begin{equation}
f_j(-\bar k)=-\sigma(\bar k+\bar M_j)\,e^{-\pi M_j\bar k/A_{\rm BZ}}=f_j(\bar k).
\label{eq:fjeven}
\end{equation}
This relation is the counterpart of the constraint $u_{-\mathbf k}\propto u_{\mathbf k}$ from inversion.

\subsection{\texorpdfstring{$(\tilde u_{\bar k})_j=\gamma_jf_j(\bar k)$}{Form of the components}}
\label{app:components}

Because the argument principle in Appendix~\ref{app:zeros} counts zeros with their multiplicities, the component $(\tilde u_{\bar k})_j$ has only one zero in the BZ, which is simple and lies at $\mathbf M_j$ as shown in the main text.
The function $f_j$ also has only one zero in the BZ, a simple zero at $\mathbf M_j$, since $\sigma$ has simple zeros only at the reciprocal-lattice points.
These zeros cancel in the ratio $(\tilde u_{\bar k})_1/f_1(\bar k)$, which is holomorphic and nonzero everywhere.
When we divide $\tilde u_{\bar k}$ by this ratio, the result is still a holomorphic vector, and the normalized state $u_{\mathbf k}$ changes only by a phase.
We denote this vector again by $\tilde u_{\bar k}$, and its first component is $f_1$.
By Eq.~\eqref{eq:boundary}, the shift of $\bar k$ by $\bar G$ multiplies $\tilde u_{\bar k}$ by $W_{\mathbf G}$ and by a factor common to the three components.
For the first component $f_1$, Eq.~\eqref{eq:fjshift} shows that this factor is $s_{\mathbf G}(\bar k)$.
Each component $(\tilde u_{\bar k})_j$ then obeys the same boundary conditions as $f_j$ [Eq.~\eqref{eq:fjshift}] and has its zero at the same position.
For the other two components, the ratio $(\tilde u_{\bar k})_j/f_j(\bar k)$ is holomorphic because the zeros cancel, and periodic because the boundary conditions are the same.
A periodic holomorphic function is bounded, as it takes all its values within the BZ, and by Liouville's theorem this ratio is a constant $\gamma_j$.
As a result, the other components have the same form $(\tilde u_{\bar k})_j=\gamma_jf_j(\bar k)$ as the first one, for which $\gamma_1=1$.

\subsection{\texorpdfstring{$\sum_j(\tilde u_{\bar k})_j^2=0$}{Identity among the components}}
\label{app:identity}

The signs $(W_{\mathbf G})_{jj}$ in Eq.~\eqref{eq:fjshift} square to one.
The three functions $f_j^2$ then obey the same boundary conditions, $f_j(\bar k+\bar G)^2=s_{\mathbf G}(\bar k)^2f_j(\bar k)^2$, which are those of a lowest-Landau-level wave function with two flux quanta.
Since the lowest Landau level with two flux quanta through the BZ has only two linearly independent wave functions, the three functions $f_j^2$ obey a linear relation $\sum_ja_jf_j^2=0$.
When we replace $\bar k$ by $\omega\bar k$ in this relation and use Eq.~\eqref{eq:fjrot}, we obtain another relation $\sum_ja_{j+1}f_j^2=0$.
Because $f_1^2$ and $f_2^2$, which vanish at different points, are linearly independent, the relation is unique up to a factor, and the two relations give $a_{j+1}=\chi a_j$ with $\chi^3=1$, that is, $(a_1,a_2,a_3)\propto(1,\chi,\chi^2)$.
To find $\chi$, we evaluate the relation at $\bar k=\bar M_1$, where $f_1$ vanishes, and obtain $\chi f_2(\bar M_1)^2+\chi^2f_3(\bar M_1)^2=0$.
Together with $f_3(\bar M_1)/f_2(\bar M_1)=-\omega^2e^{\pi(M_3-M_2)\bar M_1/A_{\rm BZ}}=-i\omega^2$, this gives $\chi=\omega^2$.
The relation is then $f_1^2+\omega^2f_2^2+\omega f_3^2=0$.
In the gauge $\tau=\omega$, Eq.~\eqref{eq:idealband} gives $\sum_j(\tilde u_{\bar k})_j^2=f_1^2+\omega^2f_2^2+\omega^4f_3^2$, which equals the left-hand side of this relation.
This proves Eq.~\eqref{eq:nullidentity}.

\section{Eigenstates of \texorpdfstring{$\mathbf n\cdot\mathbf L$}{n.L}}
\label{app:spin1}

Here we find the eigenstates of $\mathbf n\cdot\mathbf L$ for a real vector $\mathbf n$, such as the one in Eq.~\eqref{eq:nL}.
We then show, conversely, that a nonzero vector $\mathbf v$ with $\mathbf v\cdot\mathbf v=\sum_jv_j^2=0$ is the top eigenstate of $\hat{\mathbf n}\cdot\mathbf L$ for a direction $\hat{\mathbf n}$ fixed by $\mathbf v$ itself.
Together with Eq.~\eqref{eq:nullidentity}, this makes the ideal band the top eigenstate of $\hat{\mathbf n}_\sigma\cdot\mathbf L$.

We denote the direction of $\mathbf n$ by $\hat{\mathbf n}=\mathbf n/|\mathbf n|$.
We choose unit vectors $\hat{\mathbf e}_1$ and $\hat{\mathbf e}_2$ perpendicular to $\hat{\mathbf n}$ such that $\hat{\mathbf e}_1\times\hat{\mathbf e}_2=\hat{\mathbf n}$.
For a three-component vector $\mathbf v$, the generators $(L_\mu)_{\alpha\beta}=-i\epsilon_{\mu\alpha\beta}$ give
\begin{equation}
(\mathbf n\cdot\mathbf L)\,\mathbf v=i\,\mathbf n\times\mathbf v.
\label{eq:nLcross}
\end{equation}
This relation gives $(\mathbf n\cdot\mathbf L)\hat{\mathbf n}=0$ and
\begin{equation}
(\mathbf n\cdot\mathbf L)\,\mathbf v_\pm=\pm|\mathbf n|\,\mathbf v_\pm,\qquad\mathbf v_\pm=\frac{\hat{\mathbf e}_1\pm i\hat{\mathbf e}_2}{\sqrt2}.
\label{eq:eigvec}
\end{equation}
The eigenvalues are $-|\mathbf n|$, $0$, and $|\mathbf n|$.
The top eigenstate $\mathbf v_+$ depends only on $\hat{\mathbf n}$ and is the spin-1 coherent state along $\hat{\mathbf n}$.
Its complex conjugate is $\mathbf v_-$, and $\mathbf v_+\cdot\mathbf v_+=0$ since $\hat{\mathbf e}_1$ and $\hat{\mathbf e}_2$ are orthonormal.

Conversely, for a nonzero vector $\mathbf v$ with $\mathbf v\cdot\mathbf v=0$, we define
\begin{equation}
\hat{\mathbf n}=\frac{-i\,\mathbf v^*\times\mathbf v}{|\mathbf v|^2}.
\label{eq:nfromv}
\end{equation}
This vector is real, since complex conjugation reverses the sign of $\mathbf v^*\times\mathbf v$.
With $(\mathbf v^*\times\mathbf v)\times\mathbf v=|\mathbf v|^2\mathbf v$, Eq.~\eqref{eq:nLcross} gives $(\hat{\mathbf n}\cdot\mathbf L)\mathbf v=i\,\hat{\mathbf n}\times\mathbf v=\mathbf v$.
Since the eigenvalues of $\hat{\mathbf n}\cdot\mathbf L$ are $0$ and $\pm|\hat{\mathbf n}|$ by Eq.~\eqref{eq:eigvec}, $\hat{\mathbf n}$ has unit length and $\mathbf v$ is the top eigenstate of $\hat{\mathbf n}\cdot\mathbf L$.
Because the matrices $L_\mu$ are purely imaginary, $\mathbf v^*$ is the bottom eigenstate with the eigenvalue $-1$, and $\hat{\mathbf n}$ is the eigenstate with the eigenvalue $0$.
These three states are orthogonal to one another because their eigenvalues are different.
In the gauge $\tau=\omega$, Eq.~\eqref{eq:nullidentity} gives $u_{\sigma\mathbf k}\cdot u_{\sigma\mathbf k}=0$.
The ideal band $u_{\sigma\mathbf k}$ is then the top eigenstate of $\hat{\mathbf n}_\sigma\cdot\mathbf L$ with $\hat{\mathbf n}_\sigma$ given by Eq.~\eqref{eq:nfromv}, and its complex conjugate $u_{\sigma\mathbf k}^*$ is the bottom one.

\section{Many-body calculations}
\label{app:ed}

Here we give the many-body Hamiltonian, the one-body terms of the filled bands, and the details of the exact diagonalization.

\subsection{Many-body Hamiltonian}

We consider $\hat H=\hat h_{\rm kin}+\frac{1}{2A}\sum_{\mathbf q}V_{\mathbf q}:\hat\rho_{\mathbf q}\hat\rho_{-\mathbf q}:$ with the Coulomb interaction $V_{\mathbf q}=2\pi Va/|\mathbf q|$, where $A$ is the sample area and a uniform neutralizing background removes the $\mathbf q=0$ term.
The density $\hat\rho_{\mathbf q}$ is projected onto the top band, and the two lower bands are filled and enter through their static Hartree--Fock self-energy.

\subsection{One-body terms of the filled bands}
\label{app:selfenergy}

For a density-density interaction, the Hartree--Fock self-energy of all three filled bands is that of a filled unit cell, which is a constant.
The self-energy of the two lower bands is therefore this constant minus that of the filled top band, which is a constant Hartree term plus the Fock term $\Sigma_{\rm F}(\mathbf k)=-\frac{1}{A}\sum_{\mathbf q}V_{\mathbf q}|\langle u_{\mathbf k}|u_{\mathbf k+\mathbf q}\rangle|^2$.
At small $\mathbf q$, the squared form factor is $1-q_aq_bg_{ab}$, and the angular average of $q_aq_bg_{ab}$ is proportional to $\operatorname{tr}g=|\Omega|$ in an ideal band, which helps explain why the exchange gain is smaller where $|\Omega|$ is larger~\cite{Abouelkomsan2023Metric,JiYang2024}.
The electrons in the top band thus feel $\varepsilon(\mathbf k)-\Sigma_{\rm F}(\mathbf k)$ up to a constant.
Under the particle-hole transformation within the top band, normal ordering of the interaction generates the one-body term $-\Sigma_{\rm F}(\mathbf k)$ for the holes, and the one-body terms change sign, so the holes feel $-\varepsilon(\mathbf k)$ up to a constant.

\subsection{Exact diagonalization}
\label{app:edmethod}

In the projected problem, $\varepsilon=0$, and the $\nu=2/3$ problem becomes that of $N/3$ holes with the interaction alone, whose spectrum is the same up to a constant.
We diagonalize it on the torus of $N=36$ unit cells spanned by $6\mathbf a_1$ and $6\mathbf a_2$, using momentum conservation and the point-group symmetries of the torus.
On this torus, folding the center-of-mass momentum sectors of the Laughlin state at one-third filling places all three candidate ground states at zero momentum~\cite{BernevigRegnault2012}.
In the FCI criterion of the main text, $E_4$ is the lowest energy of the remaining states at any momentum.
The spectral flow of Fig.~\ref{fig:ed}(b) uses twisted boundary conditions, in which the boundary phase $\phi$ along one side of the torus shifts the momentum grid by the fraction $\phi/2\pi$ of its spacing.

\bibliography{refs}

\end{document}